\documentclass[prl,aps,twocolumn,preprintnumbers,amsmath,amssymb,superscriptaddress,showpacs]{revtex4-2}

\usepackage[colorlinks,bookmarks=true,citecolor=blue,linkcolor=red,urlcolor=blue,citecolor=blue]{hyperref}

\usepackage{graphicx}
\usepackage{subfigure}
\usepackage{amssymb,amsmath}
\usepackage{color}
\usepackage{ulem}
\usepackage{lineno}

\graphicspath{ {figs/} }

\begin{document}


\title{Two-dimensional Coherent Spectroscopy of Composite Collective Excitations}

\author{B. Demazure}
\affiliation{PSI Center for Scientific Computing, Theory and Data, Paul Scherrer Institute, CH-5232 Villigen-PSI, Switzerland}
\affiliation{Institute of Physics, Ecole Polytechnique F\'ed\'erale de Lausanne (EPFL), CH-1015 Lausanne, Switzerland}
	
\author{G. S. Uhrig}
\affiliation{Condensed Matter Theory, Department of Physics, TU Dortmund University,  Otto-Hahn-Stra\ss{}e 4, 44227 Dortmund, Germany}
	
\author{B. Normand}
\affiliation{PSI Center for Scientific Computing, Theory and Data, Paul Scherrer Institute, CH-5232 Villigen-PSI, Switzerland}
	
\date{\today}

\begin{abstract}
Two-dimensional coherent spectroscopy (2DCS) offers a uniquely powerful means of unlocking the nonlinear response of a system. One route to the ultrafast control of collective excitations in quantum materials is by coherent THz driving of lattice modes (phonons), whose intrinsic coupling to the electronic and magnetic degrees of freedom creates hybridized composite excitations. Focusing on phonon-driven nonequilibrium quantum magnetism, we show that the composite nature of these nonlinear ``magnetophononic'' excitations is reflected in 2DCS spectra by the presence of diagonal streak features. Their origin lies in decomposition of such excitations into their elementary constituents, which are available over a continuous range of energies. To stress the ubiquity of 2DCS streaks as the fingerprint of intrinsic continuum dynamics, which goes far beyond conventional disorder interpretations, we compute 2DCS spectra for the spin-Peierls chain material CuGeO$_3$. 
\end{abstract}

\maketitle

\textit{Introduction.---}Advances in the technology of shaping ultrafast and ultra-intense laser pulses over wide frequency ranges \cite{basov17,salen19,buzzi18} have enabled the creation and control of many nonequilibrium phenomena \cite{delaTorre2021}. The origins of these phenomena lie in nonlinear processes, meaning those involving hybrid states and resonances composed of multiple elementary constituents, which are reflected in the higher-order response functions of the system \cite{boyd20}. With a view to the collective excitations of quantum materials, which lie in a THz frequency range similar to that of the lattice excitations, we will consider coherent phonon driving as a highly frequency-specific control mechanism. Phenomena induced by the selective driving of resonant phonons include superconductivity \cite{liu20}, ferroelectricity \cite{manko17}, ferromagnetism \cite{disa23}, and multiferroicity \cite{basin24}, while phononic driving has also been suggested to induce multipolar order \cite{hart25} and, more generally, to control the Floquet physics of electronic states \cite{huebe18}. Phononic control of excited states has been effected in multiple contexts, including in magnetic systems with \cite{disa20,afana21,mashk21} and without \cite{giorg23} long-ranged dipolar order

Two-dimensional coherent spectroscopy (2DCS) is a method that uses the time delay in a pump-pump-probe protocol to effect a systematic analysis of the nonlinear response at all orders. This makes it ideally suited for investigating the nonlinear coupling of different degrees of freedom, and hence the composite nature of the excitations associated with phononic driving. Extensive application of 2DCS methods to systems with discrete energy levels has established a clear understanding of physical processes behind the characteristic peaks in the 2DCS response \cite{Mukamel1999,Hamm2012}, and to date THz 2DCS in condensed matter has followed the conventional disorder interpretation of peak-broadening \cite{Liu2025}. 2DCS methods have been applied in condensed matter to analyze nonlinearly coupled phonons \cite{Johnson2019}, magnons \cite{Lu2017,Zhang2024nl,Huang2024}, and plasmons in superconductors \cite{liu24,salvador2024}. They have also been considered as a means of observing fractionalization in quantum magnetic models and materials hosting spinons \cite{wan2019,choi2020,Potts24sg,breni24,breni25pp,watan25}, whose characteristic feature is extended diagonal streaks in the 2DCS spectrum. 

In this Letter, we show that 2DCS streaks are a far more general fingerprint of the presence of composite collective excitations involving different degrees of freedom. We use a generic model of a paramagnetic Heisenberg spin system driven by a single infrared-active phonon. The composite magnetophononic excitations are phonon-bitriplon hybrids and the nonlinear excitations are pairs or higher multiplets of these hybrids. By controlling the hybridization parameters, we demonstrate how streak patterns in the 2DCS spectra arise not from disorder but from the energetic continuum of the bitriplon disperson, and allow such composite nonlinear excitations to be decomposed (``fractionalized'') back into their constituents. We extend the concept by discovering extended streak features in the 2DCS spectrum of the spin-Peierls chain compound CuGeO$_3$ and discuss the broad applications of 2DCS in nonequilibrium condensed-matter systems. 

\begin{figure}[t]
\includegraphics[width=0.96\linewidth]{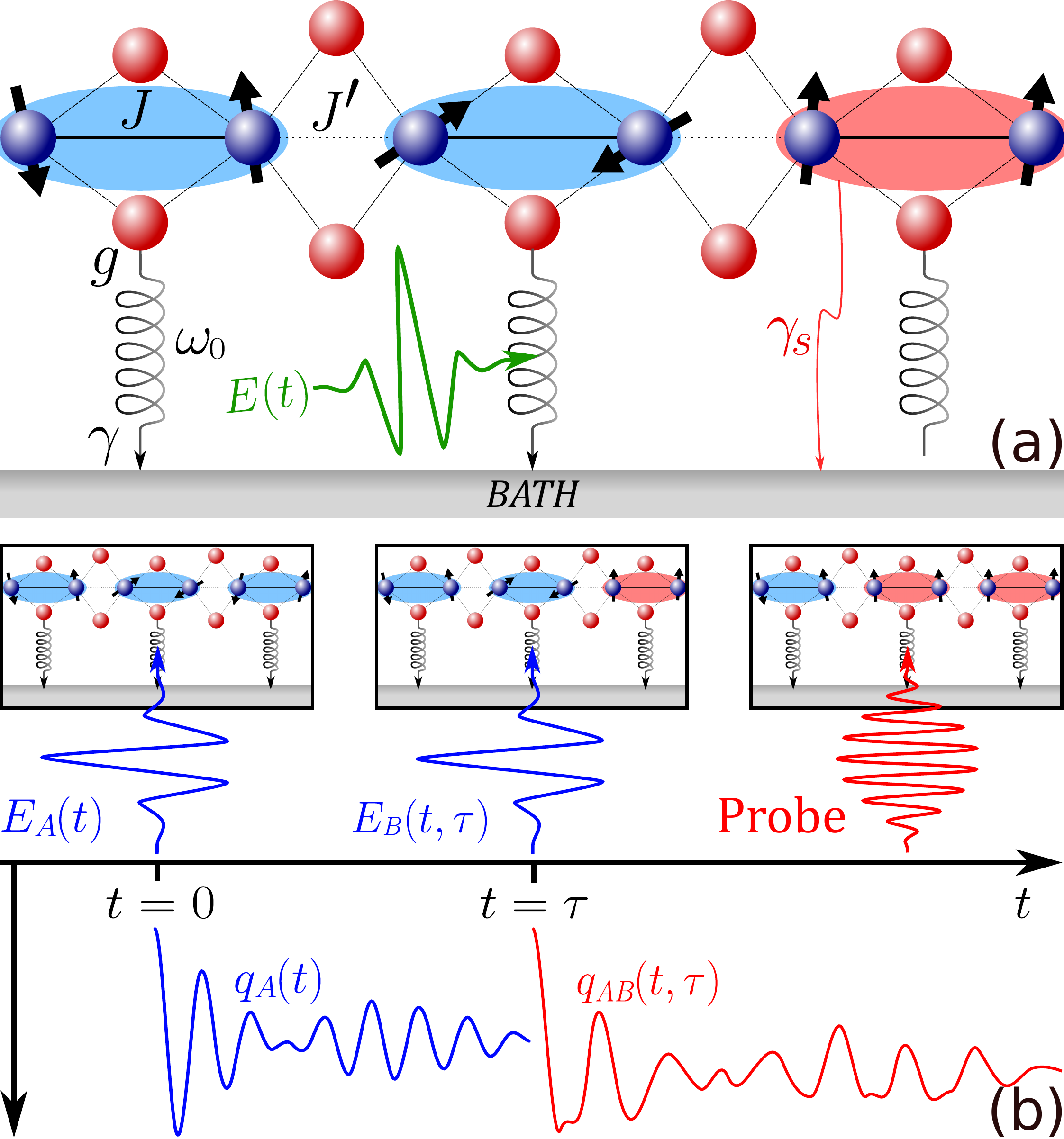}
\caption{{\bf Two-dimensional coherent spectroscopy for a magnetophononic system.} (a) Schematic representation of an alternating spin chain with interaction parameters $J$ and $J'$, spin damping $\gamma_{\rm s}$, and coupling $g$ to the strong bond ($J$). Blue ellipses denote dimer singlets and the red ellipse a triplon excitation. The optical phonon has frequency $\omega_0$ at $q = 0$ and damping $\gamma$ (from Ref.~\cite{demazure2025}). (b) Schematic representation of the 2DCS protocol. The two incident THz pulses, A and B (blue), have identical peak electric fields $E_0$, widths $T_p = 2\pi n/\omega_0$ with $n = 3$, and central frequencies $\omega_0$, and have temporal separation $\tau$. The system properties are probed at a later time $t$ by an independent laser (red).} 
\label{fig:scheme}
\end{figure}

\textit{Model and Method.---}We consider the minimal magnetophononic model of Fig.~\ref{fig:scheme}(a), consisting of an alternating Heisenberg chain coupled to a phonon of energy $\omega_0$ \cite{yarmo21,yarmo23,demazure2025}. The coupling of site spins ($\vec{S}_i$) to bond phonons ($b_i^\dag$) has the form  $H_{\rm sp} = \sum_i g (b_i + b_i^\dag) \vec{S}_i \! \cdot \! \vec{S}_{i+1}$, whence a single driven phonon drives pairs of spin excitations with total spin $S = 0$. To compute the dynamics of this open quantum system, driven by laser pulses and  dissipative through damping terms $\gamma$ and $\gamma_{\rm s}$ [Fig.~\ref{fig:scheme}(a)], we apply a mean-field decoupling and the Lindblad formalism \cite{lindb76,breue07,weiss21} to obtain equations of motion governing the evolution of three phonon and $3N$ triplon expectation values \cite{yarmo23,demazure2025}. The triplon dispersion with chain alternation parameter $\lambda = J'/J = \lambda$ is $\omega_k = J \sqrt{1 - \lambda \cos k}$, and we use the illustrative value $\lambda = 1/2$. In one spatial dimension, the density of triplon states peaks at the lower and upper band edges (which we denote by $\omega_{\rm lbe}$ and $\omega_{\rm ube}$) \cite{yarmo23,demazure2025}, yielding the strongest nonequilibrium effects for driving close to these frequencies. 

2DCS is based on the pump-pump-probe protocol represented in Fig.~\ref{fig:scheme}(b). A practical magnetophononic experiment is likely to require a general probe system unrelated to the electric field of the pump, but of course with coherent timing. The nonlinear response is obtained by subtracting two single-pulse responses and we will study the phonon displacement coordinate $q_{\rm NL}(t,\tau) = q_{\rm AB}(t,\tau) - q_{\rm A}(t) - q_{\rm B}(t - \tau)$. Fourier transformation (FT) of the 2D $(\tilde{t},\tau)$ dataset from the quadrant $\tilde{t} = t - \tau > 0$, $\tau > 0$ to 2D frequency space presents an inherent data-processing problem, because the instantaneous switch-on in the $\tau$ direction leads to strong vertical streaks in the $(\omega_t,\omega_\tau)$ plane. We therefore effect a careful separation of intrinsic dynamical features from FT artifacts by applying a systematic windowing protocol in $(\tilde{t},\tau)$, as explained in Ref.~\cite{demaz26b}. 

\begin{figure}[t]
\includegraphics[width=\linewidth]{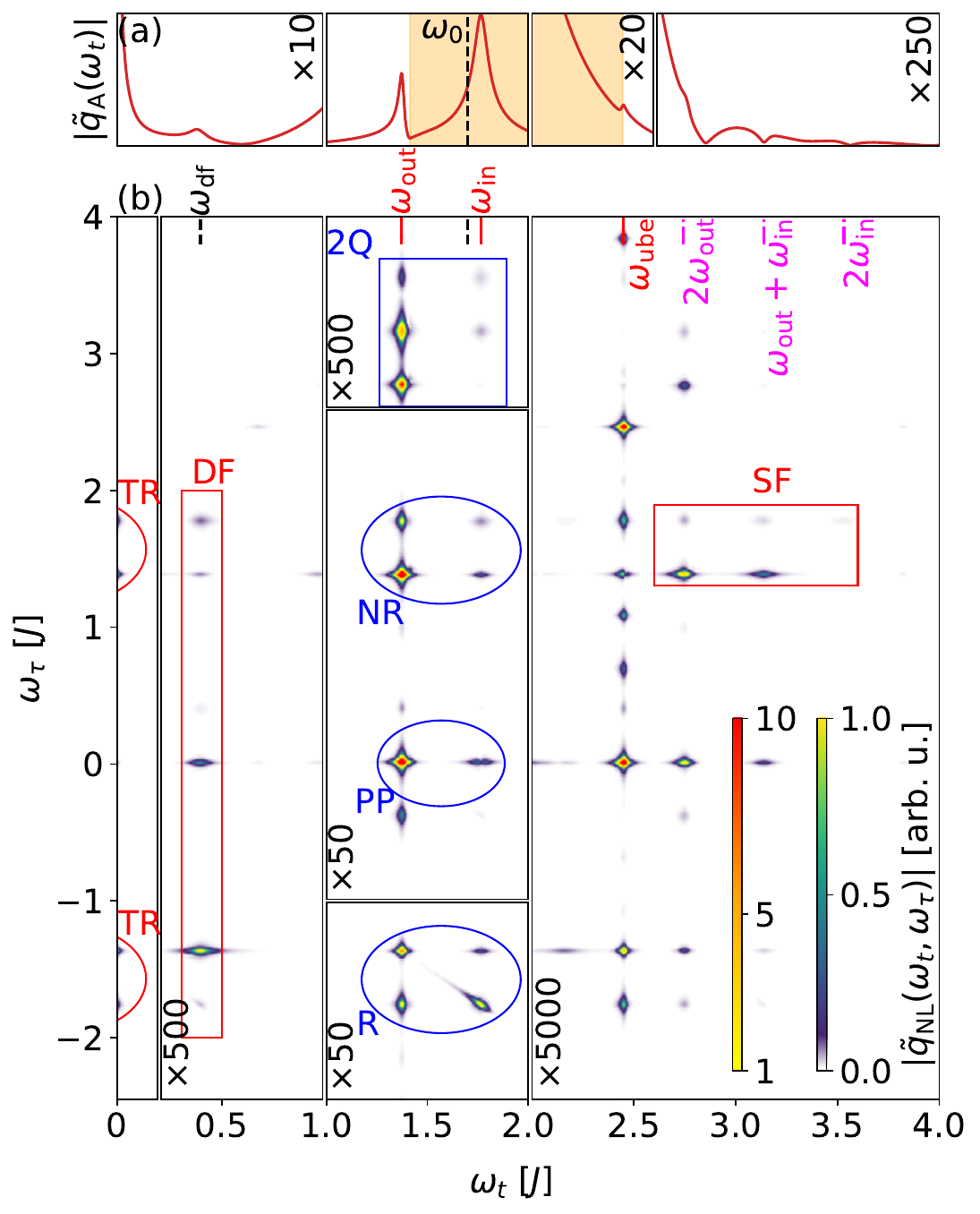}
\caption{{\bf Intrinsic magnetophononic dynamics in 1D and 2D frequency space.} (a) Phonon displacement spectrum, $\tilde{q}(\omega_t)$, obtained from a pump-probe protocol with $E_0 = 0.02 \omega_0$, $\omega_0 = 1.7J$, and $g = 0.5J$ \cite{demazure2025}. Beige coloring marks the continuum of bitriplon energies. (b) FT of windowed $q_{\rm NL} (t,\tau)$ data, $\tilde{q}_{\rm NL} (\omega_t,\omega_\tau)$, shown on a variable linear scale to assure the visibility of peaks in every region of the spectrum. Red labels indicate the second-order and blue labels the third-order nonlinear response features.}
\label{fig:realqspectrum}
\end{figure}

\textit{Results.---}We recall that magnetophononic dynamics are characterized on one frequency axis by the mutually repelling hybrid states shown in Fig.~\ref{fig:realqspectrum}(a). These are phonon-bitriplon composites \cite{demazure2025} that form between the driving phonon frequency and the closest bitriplon band edge, defining two characteristic frequencies for a broad hybrid within the band (centered at $\omega_{\rm in}$) and a sharp hybrid repelled outside it ($\omega_{\rm out}$). These two peaks are accompanied by nonlinear features at the sum and difference frequencies, the latter corresponding to a slow beat in the envelope of the time trace \cite{demazure2025} that can be obscured by the divergence occurring at low frequency.

\begin{figure*}[t]
\includegraphics[width=\linewidth]{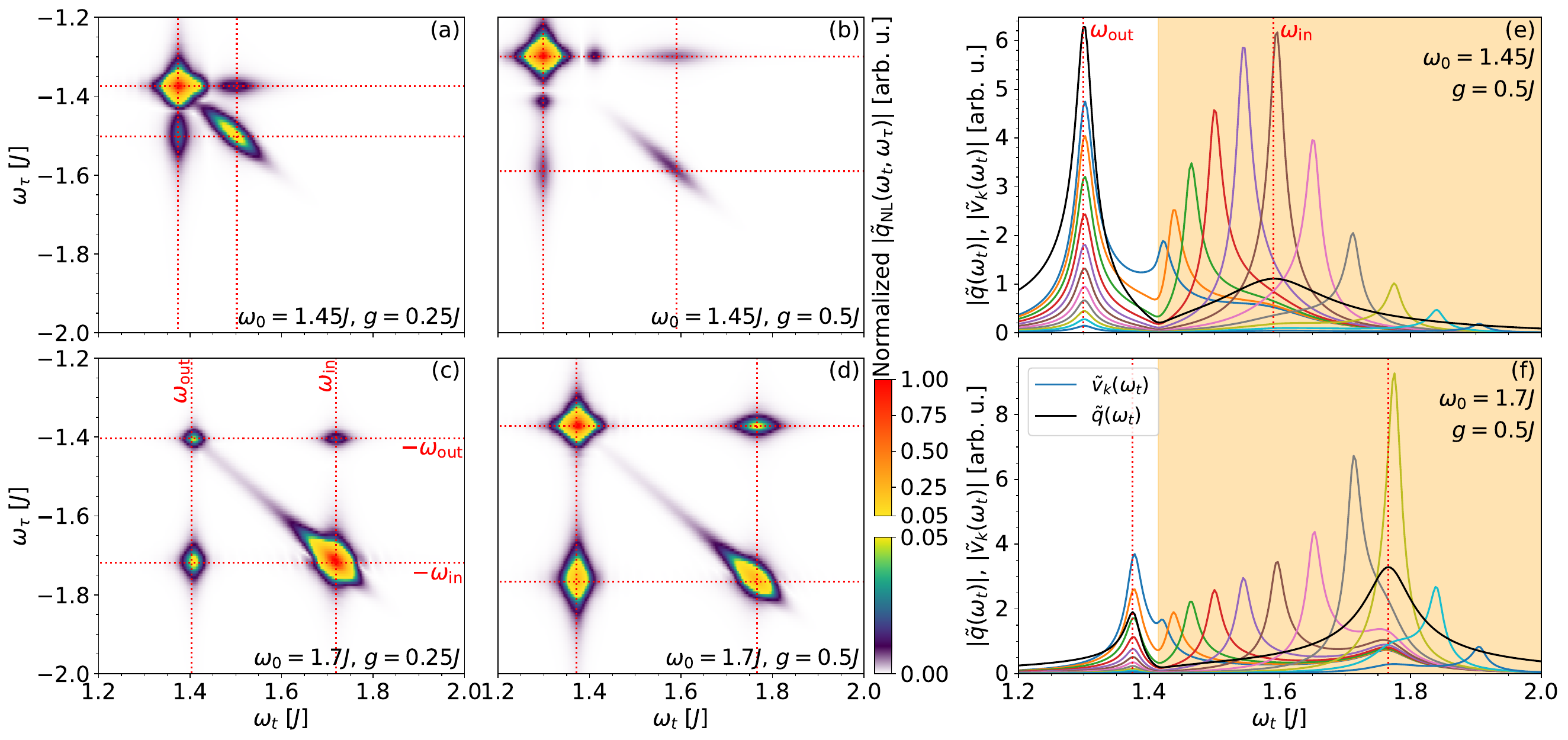}
\caption{{\bf Rephasing streaks.} 2DCS spectra of the phonon displacement, \(\tilde{q}_{\rm NL}(\omega_t,\omega_\tau)\), in the energy window of the R square. We compare driving phonon frequencies $\omega_0 = 1.45J$ (a,b) and \(\omega_{0}=1.7J\) (c,d) at fixed driving electric field \(E_{0} = 0.02 \omega_{0}\), with spin-phonon couplings \(g = 0.25J\) (a,c) and \(g = 0.5J\) (c,d). The red dotted lines indicate the values of \(\omega_{\rm out}\) and \(\omega_{\rm in}\) in each panel. (e,f) Phonon coordinate, $\tilde{q} (\omega_t)$ (black lines), and bitriplon creation coefficient, $\tilde{v}_{k} (\omega_t) \equiv \langle t_k^\dag t_{-k}^\dag \rangle (\omega_t)$ (colored lines), characterizing the hybrid-state response, calculated with $g = 0.5J$ for driving phonon frequencies $\omega_0 = 1.45 J$ (e) and $\omega_0 = 1.7J$ (f). Only a selection of  $\tilde{v}_{k} (\omega)$ lines with $k = 20\pi l/N$ (for integer $l$) is  shown.}
\label{fig:rstreak}
\end{figure*}

Turning to the 2DCS spectrum, Fig.~\ref{fig:realqspectrum}(b) shows a clear separation of second- and third-order peak clusters. The former arise due to processes known as Terahertz rectification (TR) and sum- and difference-frequency generation (SF and DF), 
the latter due to two-quantum (2Q), non-rephasing (NR), pump-probe (PP), and rephasing (R) processes \cite{Mukamel1999,Liu2025}. In magnetophononic dynamics, a single peak becomes a 2, 4, or 6-peak cluster due to the mutual repulsion of hybrids, with the key characteristic frequency being the splitting $\omega_{\rm df} = \omega_{\rm in} - \omega_{\rm out}$, which dictates the separation of all peaks in each cluster (at the SF and 2Q peaks we find the three frequencies $2\omega_{\rm out}$, $\omega_{\rm out} + \omega_{\rm in}$, and $2\omega_{\rm in}$). 

The peak amplitudes in the 2DCS spectrum of Fig.~\ref{fig:realqspectrum}(b) are strongly heterogeneous, and we have attempted to display them together using a multiplicative prefactor and two linear scales. Each contribution is expressed by different components of the susceptibilities $\chi^{(2)}$ or $\chi^{(3)}$, and its nature can be read from the scaling of the peak amplitudes, which at low driving fields show $E_0^2$ and $E_0^3$ form. In general we find that the deviations from scaling at higher $E_0$ take the form of a negative feedback \cite{demaz26b}, with the relative peak amplitudes between clusters also changing as $g$ is increased. 

The most striking property visible in Fig.~\ref{fig:realqspectrum}(b) is the clear elongation of some peaks and the presence of significant diagonal streaks. In a conventional 2DCS interpretation, these effects are ``inhomogeneous broadening'' arising from disorder in the energy distributions, but our model has no disorder at all. The clearest feature for our system parameters is the strong antidiagonal streak in the R square, which we analyze in Figs.~\ref{fig:rstreak}(a-d) by changing the size of the square ($\omega_{\rm df}$) using its dependence on $g$ and $|\omega_0 - \omega_{\rm lbe}|$. In all cases, the $(\omega_{\rm out}, - \omega_{\rm out})$ peak is the strongest and sharpest, while the $(\omega_{\rm in}, - \omega_{\rm out})$ and  $(\omega_{\rm out}, - \omega_{\rm in})$ peaks are symmetric, rather weak, and elongated about $\omega_{\rm in}$. However, the $(\omega_{\rm in}, - \omega_{\rm in })$ feature is less a peak than a strong streak spanning much of the R square and extending outside it; its intensity is quite symmetrical for $\omega_0 = 1.45 J$ [Figs.~\ref{fig:rstreak}(a,b)] but strong only inside the R square for $\omega_0 = 1.7J$ [Figs.~\ref{fig:rstreak}(c,d)]. 

\textit{Decoding streaks.---}To discuss the origin of these streaks, the physical interpretation of R features is an ``echo'' process, where a state excited by the first pulse is deexcited by the second, resulting in a strong response at $\omega_t = - \omega_\tau$ due to the compensation of dephasing, as in spin echoes \cite{Mukamel1999}. The streaks in Figs.~\ref{fig:rstreak}(a-d) indicate that excited states are present over a continuum of energies, and that the echo process has strong matrix elements over part of this continuum. To identify the contributing states, in the pump-probe spectra shown in Figs.~\ref{fig:rstreak}(e,f) we decompose the composite hybrid excitations by examining the phonon ($q$) and bitriplon degrees of freedom separately; to characterize the bitriplons we study the FT of the $k$-resolved triplon pair-creation expectation value, $v_{k} (t) = \langle t_k^\dag t_{-k}^\dag \rangle (t)$ \cite{yarmo21}. 

\begin{figure*}[t]
\includegraphics[width=\linewidth]{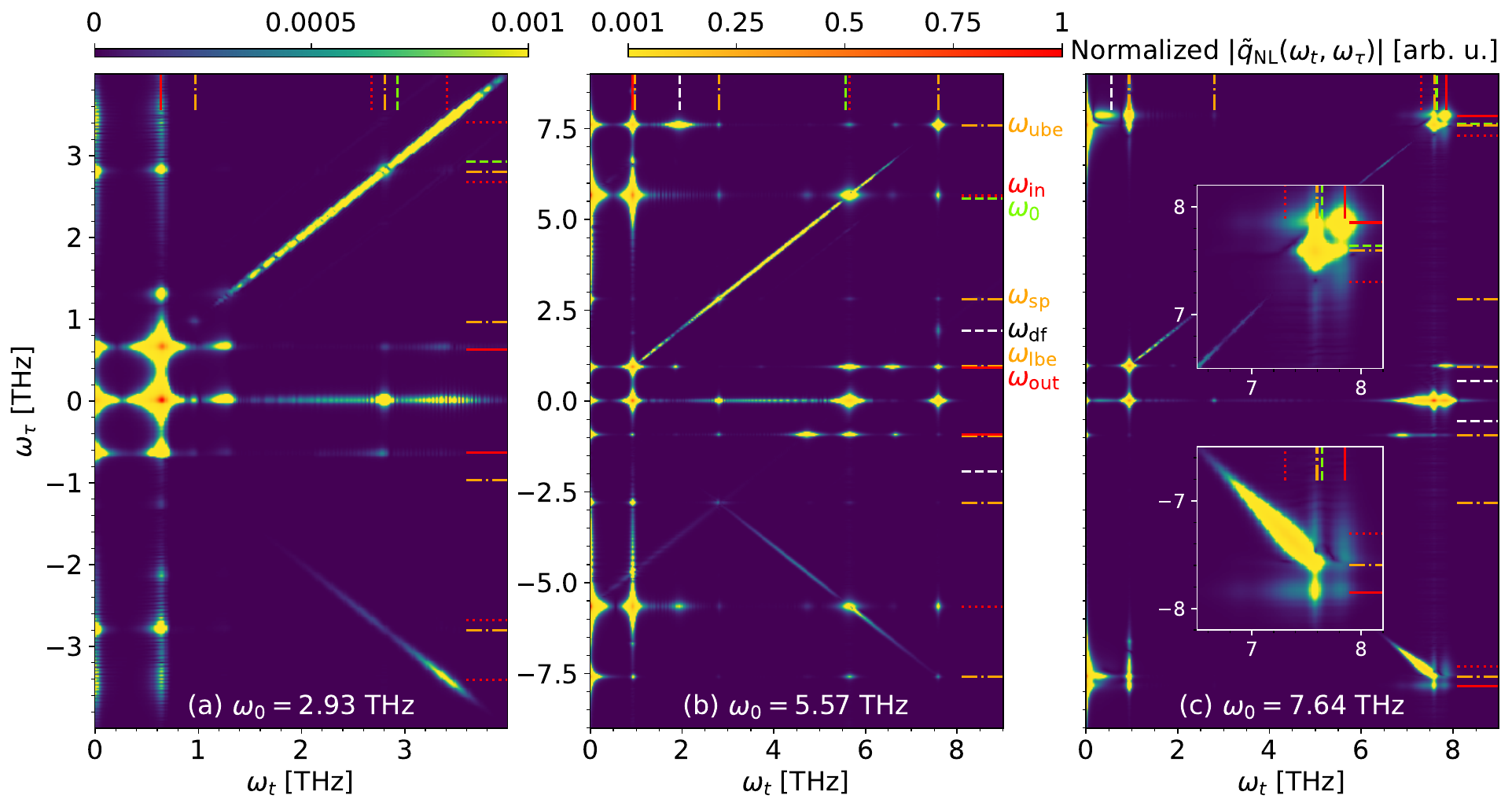}
\caption{{\bf 2DCS spectra for the quantum material CuGeO$_3$.} \(\tilde{q}_{\rm NL}(\omega_t,\omega_\tau)\) obtained by magnetophononic driving of the CuGeO$_3$ bitriplon dispersion by a single phonon mode (green lines) of frequency \(\omega_{0} = 2.92\)~THz (a), 5.57~THz (b), or 7.64~THz (c). The spin-phonon coupling is \(g = 0.5J = 5.76\)~meV. Solid red lines mark $\omega_{\rm out}$, dashed red lines different composite \(\omega_{\rm in}\) excitations, orange lines mark \(\omega_{\rm lbe}\), \(\omega_{\rm ube}\), and the saddle point at $\omega_{\rm sp} = 2.78$~THz, and white lines the leading $\omega_{\rm df}$ value.}
\label{fig:cugeo3}
\end{figure*}

We observe that the excitation of bitriplon modes across the $\omega_{\rm in}$ peak is quite symmetrical (in fact for all $g$) when $\omega_0 = 1.45J$ [Fig.~\ref{fig:rstreak}(e)], whereas for $\omega_0 = 1.7J$ there is a more continuous bitriplon distribution between $\omega_{\rm lbe}$ and $\omega_{\rm in}$, which is cut off quite rapidly beyond $\omega = 1.9$ [Fig.~\ref{fig:rstreak}(f)]. These results match precisely with the streak lengths in Figs.~\ref{fig:rstreak}(a-d). The cut-off is due to $k$-dependent coefficients that enter the matrix elements, specifically the fact that $y'_k = J (1 - \omega_k^2/J^2)/2 \omega_k$~\cite{yarmo23} vanishes at the band center, effectively cutting off phonon-bitriplon coupling at $\omega_t = 2J$ \cite{demazure2025}. We conclude that streaks are the consequence of the continuum of energies present in the bitriplon dispersion and their visibility depends on the matrix elements governing the hybridization of each bitriplon component with the driving phonon to form the composite excitation.

One of the most powerful properties of 2DCS is to reveal all the different channels by which nonlinear processes may take place. In this regard, the R-square peaks at $(\omega_{\rm in}, - \omega_{\rm out})$ and $(\omega_{\rm out}, - \omega_{\rm in})$ are an unambiguous signature of both the phonon-bitriplon hybridization and the nonlinear interaction of the resulting composites, whose nature is again reflected in the elongation of these two peaks [Figs.~\ref{fig:rstreak}(a-d)]. We remark in passing on the presence of features in the 2DCS spectra when $\omega_t$ or $\omega_\tau = \omega_{\rm lbe}$ [Figs.~\ref{fig:rstreak}(b)] or $\omega_{\rm ube}$ [Fig.~\ref{fig:realqspectrum}(b)]; these frequencies have no discernible fingerprints in the pump-probe spectra \cite{demazure2025}, but are clearly involved in certain nonlinear processes with enhanced matrix elements. 

Turning to the widths of these intrinsically elongated peaks and streaks, the peak widths are a consequence of finite quasiparticle lifetimes, known in a standard 2DCS interpretation as ``homogeneous broadening.'' In a disorder-free many-body system, the lifetimes are dictated by interparticle interactions and hence provide another essential diagnostic of correlation effects. In the minimal model we study, triplon interactions are neglected and their lifetime is approximated by $1/\gamma_{\rm s}$. We have verified \cite{demaz26b} that both the peak and streak widths are governed only by $\gamma_{\rm s}$ and the phonon damping $\gamma$, remaining completely independent of $g$ and $\omega_0$, which is the exact opposite of the streak lengths.  Specifically, most of the composite excitations characterized in Figs.~\ref{fig:realqspectrum} and \ref{fig:rstreak} (all $\omega_{\rm out}$-related peaks) are set by $2\gamma_s$, meaning by the bitriplon lifetimes, whereas some of the $\omega_{\rm in}$-related peaks show a dependence on $\gamma$. The fact that the streak widths are set uniformly by $2\gamma_s$ reflects that the broadening of composites is carried over from the hybridization of the bitriplon continuum.

\textit{Quantum magnetic materials.---}To verify the importance of 2DCS streaks in experiment, we take as an example the spin-Peierls compound CuGeO$_3$. The manifestly large $g$ and coinciding spin and lattice excitation energies make CuGeO$_3$ a clear candidate for magnetophononic driving \cite{yarmo23}. The small gap and wide band of its spatially 2D triplon dispersion change the physics from that of our illustrative model \cite{demazure2025}. In Fig.~\ref{fig:cugeo3} we show 2DCS spectra obtained for a driven phonon at one of three different infrared phonon frequencies measured in CuGeO$_3$ \cite{Spitz2025}, although we do not consider the precise effects of the corresponding atomic motions on the spin interactions. One phonon [Fig.~\ref{fig:cugeo3}(a)] lies close to the saddle point in the bitriplon density of states \cite{demazure2025}, one to the band center [Fig.~\ref{fig:cugeo3}(b)], and one to $\omega_{\rm ube}$ [Fig.~\ref{fig:cugeo3}(c)]. 

Figure \ref{fig:cugeo3} reveals elongated peaks and extended streaks over wide ranges of frequency for all three positions of the driving phonon. In every case we observe extended PP peaks and multiple DF-related peaks along the lines $\omega_t$ and $\omega_\tau = \omega_{\rm out}$ [Fig.~\ref{fig:cugeo3}(a)] and $\omega_{\rm lbe}$ [Figs.~\ref{fig:cugeo3}(b,c)], which indicate the presence of multiple composite excitations even in the linear response \cite{demazure2025}. Most striking are the clear diagonal streaks for low- and mid-band driving [Figs.~\ref{fig:cugeo3}(a,b)] that cover a very extended NR region (up to 75\% of the total bandwidth) and weaker but similarly extended antidiagonal R streaks. Such extensive streaking is a consequence of the very wide triplon band in CuGeO$_3$ and the density of magnetic states being much more uniform than in the 1D model of Figs.~\ref{fig:realqspectrum} and \ref{fig:rstreak} \cite{demaz26b}. Only for phonon driving at the upper band edge [Fig.~\ref{fig:cugeo3}(c)], where the density of states in the 2D model is highest, does one find an analog of 1D model, with strong NR peaks and a relatively short R streak. 

\textit{Discussion.---}We have shown that streaks in 2DCS are a universal fingerprint of composite excitations. They appear independent of disorder effects and their origin lies in the decomposition of these hybrid excitations into their underlying constituents. This type of 2DCS decomposition has been discussed for a single set of degrees of freedom, in the context of fractionalizing the spin excitations of certain integrable \cite{wan2019,choi2020,breni24} or near-integrable quantum magnetic systems \cite{Potts24sg,breni25pp,watan24, watan25} into the underlying spinons. The key point of our work is to show that 2DCS streaks are the hallmark of any composite excitations, which can involve two or more sets of degrees of freedom. The study of more complex composites, such as phonon-driven excitations with both spin and charge character, would benefit from the generalization of 2DCS to multi-pump-probe methods known as multidimensional coherent spectroscopy (MDCS). 

Indeed the list of composite excitations arising from nonlinear processes in condensed matter is long, and we expect that THz MDCS experiments will exhibit streaks for nonlinear phononic systems \cite{foers11}, magnon-polarons \cite{bao23,sukha25}, exciton-magnons \cite{ciman26}, and electromagnons in multiferroics \cite{takah25}. Strictly within magnetophononics, composite integer-spin excitations beyond the well known two-magnon Raman signal include bimagnons \cite{loren95a,loren95b,windt01}, two-magnon bound states in frustrated magnets \cite{giorg23} and spin nematics \cite{koham18,fogh24,kim24,huang25}, and other complex resonances \cite{hernandez2025,elson26}. Although we have not dwelled here on polarization, the photons, phonons, and any accompanying spin excitations may all carry an explicit polarization, and one current research frontier is to unveil the spin-lattice coupling mechanisms \cite{Ueda2023} and verify the theoretical predictions \cite{juras19} made for chiral composite phonon-magnon excitations \cite{cui23,ueda26,bao26} that would be ideally suited to circularly polarized MDCS. 

\textit{Summary.---}Phonon driving by coherent THz light has become a ubiquitous means of creating and controlling nonequilibrium states in condensed matter. We have shown that the driven excitations are composite collective modes whose elementary building blocks and their couplings are revealed by the appearance of extended streaks in two-dimensional coherent nonlinear spectroscopy. THz 2DCS can be applied to a wide variety of composite excitations created by the coupling of charge, spin, orbital, chiral, topological, and other degrees of freedom to the driving phonons. 

\textit{Acknowledgments.---}We thank M. Ernst, F. Gao, S. Gerber, F, Johannesmann, G. Jotzu, C. Lange, Ch. R\"uegg, L. Spitz, and Z. Zhang for helpful discussions. We thank the Swiss National Science Foundation (SNF) for financial support through project 200021\_207438 and to the German Research Foundation (DFG) for support through project UH 90-14/2. The numerical calculations in this work were performed on the Merlin 7 cluster.

\bibliography{2dtsbib}

\end{document}